\documentclass[11pt]{article}

\usepackage{mathpazo}
\usepackage{graphicx} 
\graphicspath{ {./figures/} }
\usepackage{blindtext}  
\usepackage[margin=6em]{geometry}
\usepackage{setspace}
\usepackage[dvipsnames, table]{xcolor}
\usepackage{amssymb}
\usepackage{amsfonts}
\usepackage{amsthm}
\usepackage{amsmath}
\usepackage{accents}
\usepackage{dsfont}
\usepackage{caption}
\usepackage{bbold}
\usepackage{tikz}
\usepackage{setspace}
\usepackage[
    style=alphabetic,
    citestyle=numeric-comp, style=alphabetic, sorting=none, backref=true, minnames=3, maxnames=12, giveninits=true, defernumbers=true, doi=false, url=false
    ]{biblatex}
\DefineBibliographyStrings{english}{
  backrefpage={Page },
  backrefpages={Pages }
}
\newbibmacro{string+doi}[1]{\iffieldundef{doi}{#1}{\href{https://dx.doi.org/\thefield{doi}}{#1}}}
\DeclareFieldFormat[article]{title}{\usebibmacro{string+doi}{\mkbibquote{#1}}}
\DeclareFieldFormat[incollection]{title}{\usebibmacro{string+doi}{\mkbibquote{#1}}}
\DeclareFieldFormat[inproceedings]{title}{\usebibmacro{string+doi}{\mkbibquote{#1}}}
\newbibmacro{string+url}[1]{\iffieldundef{url}{#1}{\href{\thefield{url}}{#1}}}
\DeclareFieldFormat[PhDThesis]{title}{\usebibmacro{string+url}{\mkbibquote{#1}}}
\AtBeginBibliography{\sloppy}

\usepackage[colorlinks=true, linkcolor=Periwinkle, citecolor=MidnightBlue, urlcolor=black, linktocpage=true]{hyperref}
\usepackage{fancyhdr}
\usepackage[shortlabels]{enumitem} 
\usepackage{braket}
\usepackage{algorithm}
\usepackage{algpseudocode}
\usepackage{setspace}
\usepackage{mathtools} 
\usepackage{multirow,multicol}
\usepackage{array} 
\newcolumntype{P}[1]{>{\centering\arraybackslash}p{#1}} 
\makeatletter
\newcommand{\thickhline}{%
    \noalign {\ifnum 0=`}\fi \hrule height 1.2  pt
    \futurelet \reserved@a \@xhline
} 
\makeatother 
\usepackage{etoolbox}
\usepackage{cleveref}
\usepackage{makecell}
\makeatletter
\newsavebox\myboxA
\newsavebox\myboxB
\newlength\mylenA
\usepackage{tcolorbox}

\newcommand*\oline[1]{%
  \vbox{%
    \hrule height 0.5pt
    \kern0.25ex
    \hbox{%
      \kern-0.1em
      \ifmmode#1\else\ensuremath{#1}\fi
      \kern-0.1em
    }
  }
}
\allowdisplaybreaks

\newtheorem{theorem}{Theorem}
\newtheorem{lemma}[theorem]{Lemma}

\newtheorem{definition}[theorem]{Definition}

\crefname{theorem}{Theorem}{Theorems}
\crefname{lemma}{Lemma}{Lemmas}
\crefname{table}{Table}{Tables}
\crefname{figure}{Figure}{Figures}

\newcommand{\Tr}{\operatorname{Tr}}

\newcommand{\FC}{\mathcal{F}}

\newcommand{\OC}{\mathcal{O}}
\newcommand{\PC}{\mathcal{P}}

\newcommand{\UC}{\mathcal{U}}
\newcommand{\VC}{\mathcal{V}}
\newcommand{\WC}{\mathcal{W}}

\renewcommand{\vec}[1]{\boldsymbol{#1} }

\DeclarePairedDelimiter{\norm}{\|}{\|}
\DeclareRobustCommand
  \ccdots{\mathinner{\cdotp\mkern-2mu\cdotp\mkern-2mu\cdotp}}
\newcommand{\myvec}[1]{\accentset{\rightharpoonup}{#1}}

\newcommand{\acomm}{\alpha_\mathrm{comm}}

\newcommand{\acomma}{\alpha_{\mathrm{comm},a}}
\newcommand{\acommatk}{\alpha_{\mathrm{comm},a(t_k)}}
\newcommand{\ahcomm}{\hat{\alpha}_\mathrm{comm}}

\newcommand{\lcomm}{{\lambda}_\mathrm{comm}}

\newcommand{\Heff}{H_\mathrm{eff}}

\newcommand{\algobox}[1]{\begin{tcolorbox}[colback=Periwinkle!8, colframe=white, 
width=0.9\textwidth, arc=3mm, auto outer arc, ] 
{#1} 
\end{tcolorbox}}

\begin{document}

\title{Generalized analysis of Trotter extrapolation}

\author{Samson Wang \thanks{Caltech / Lawrence Berkeley National Laboratory. samsonwang@outlook.com} \; $\textit{\&}$ \; James D.~Watson \thanks{Google Quantum AI. watsonjames@google.com}}

\date{}

\maketitle

\abstract{
In this note we provide a simple generalization and unification of prior analyses of Trotter extrapolation into a single result. Specifically, we show that the output of a circuit containing Hamiltonian simulation blocks can be approximated by a quasi-probability distribution over circuit outputs where the blocks are replaced with product formulae. We give an approximation guarantee in the trace distance to the target output state, which allows approximation guarantees on general circuit outputs, including bitstring distributions from measurements on the output state. The form of the quasi-probability distribution can be constructed simply from any user-defined extrapolation method satisfying generic properties, and thus can be chosen or optimized heuristically, whilst retaining analytical guarantees. Further, as in prior analyses of Trotter extrapolation, the specific choice of an extrapolation schedule from Low--Kliuchnikov--Wiebe (2019) gives a quasi-probability distribution over circuits with exponentially improved gate depth in precision compared to a standard Trotterized circuit, at a cost of only poly-log-logarithmic multiplicative sample overhead. Our analysis extends previous results which only gave approximations for observables, or required circuits performing controlled time evolution with an ancillary register.
}

\section{Introduction}

\textit{Background.} Trotter extrapolation is a recently proposed technique for the simulation of Hamiltonian time evolution. At its core, it exploits the fact that time evolution unitaries can be approximated by a linear combination (quasi-probability distribution) of product formulae circuits, and this approximation can be much stronger than that obtainable with a single product formula. As a demonstrative example, let $\rho(T)  = e^{-iHT} \rho e^{iHT}$ be a time-evolved state we wish to simulate, and let $\widetilde{\rho}(T,r) = P(T/r)^{r}\rho  (P(T/r)^{r})^{\dag}$ be the simulation thereof with a $p$-th order product formula $P(T/r)^{r}$ using $r$ Trotter steps. The following is known from product formulae error bounds \cite{childs2021TheoryTrotter}:

\algobox{
\begin{center}
    \textbf{Standard product formulae simulation}
\end{center}
\vspace{-1em}
\begin{align}
    \big\| \widetilde{\rho}(T,r)  - \rho(T) \big\|_1 \leq \varepsilon &\quad \implies\quad \big|   \Tr[\widetilde{\rho}(T,r) O]  - \Tr[\rho(T) O] \big| \leq \varepsilon\,, \nonumber
\end{align}
\vspace{-2em}
\begin{align}\label{eq:1}
    \textit{using \# Trotter steps}\ r &= \OC\big((\acomm^{(p+1)})^{1/p}\, T^{1+1/p}\, \varepsilon^{-1/p}\big)
\end{align}
}
\noindent Here, $\acomm^{(p+1)}$ is a sum of norms of nested commutators of constituent Hamiltonians of $H$ (see Definition \ref{def:acomm}), and above and throughout this note we will assume that $O$ is an observable with bounded operator norm $\|O\|\leq 1$. The unique feature here compared to other Hamiltonian simulation techniques is the so-called commutator scaling of $\acomm^{(p+1)}$ which can often be much more refined than generic dependence on global Hamiltonian norms. This is tempered with exponentially worse scaling in $\varepsilon^{-1}$ than modern techniques such as QSVT \cite{gilyen2018QSingValTransf}. In \cite{watson2024exponentiallyReducedTrotter}, it was shown that for a symmetric (even-order) product formula, a particular quasiprobability distribution enables a much stronger approximation:
\algobox{
\begin{center}
    \textbf{Trotter extrapolation, observable error bound}
\end{center}
\begin{equation*}
    \textit{We have}\ \Big| \sum_k b_k  \Tr[\widetilde{\rho}(T,r_k) O]  - \Tr[\rho(T) O] \Big| \leq \varepsilon\,,\textit{using parameters $\{b_k, r_k\}_k$ which satisfy }
\end{equation*}
\vspace{-0.5em}
\begin{equation}\label{eq:4}
    r_k = \OC\big((\lcomm T)^{1+1/p} \log(1/\varepsilon)\big)\,,\quad \sum_k |b_k| = \OC(\log\log 1/\varepsilon) 
\end{equation}
}
\noindent Here, $\lcomm$ is constructed from $\acomm^{(p'+1)}$ for all $p'\geq p$ (see definition in Eq.~\eqref{eq:lcomm}). The parameters $\{b_k, r_k \}_k$ correspond to an extrapolation towards zero Trotter error, and we refer to this construction as \textit{Trotter extrapolation}. We see that the main appeal is that the number of Trotter steps has been exponentially suppressed in the precision parameter $\varepsilon^{-1}$.

\begin{figure}[t]
    \centering
    \includegraphics[width=0.894\linewidth]{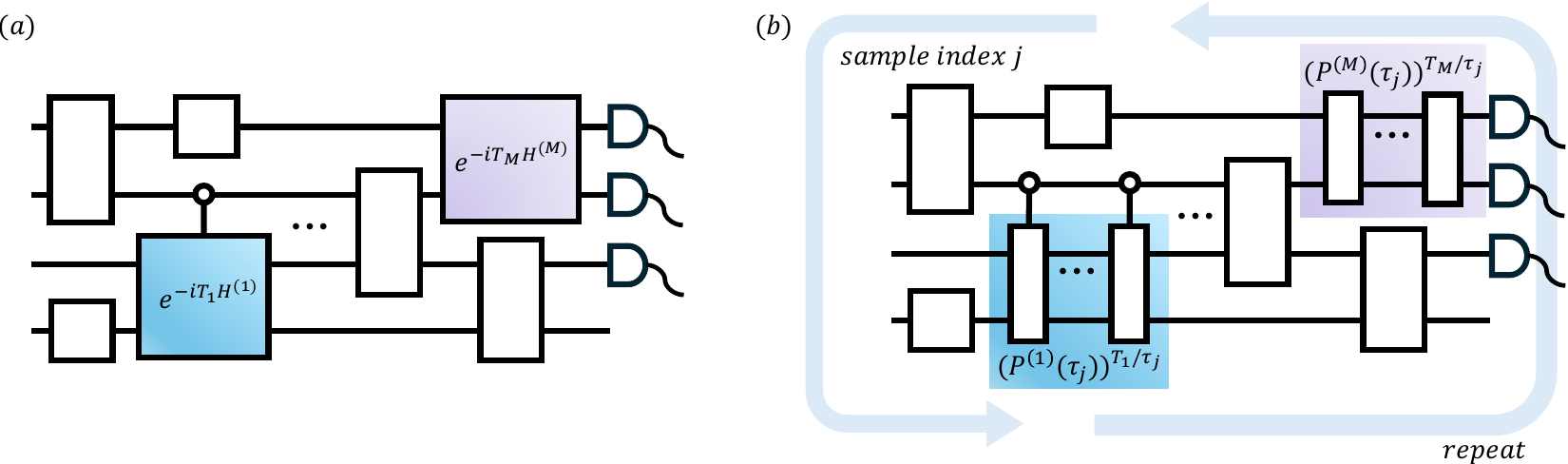}
    \captionsetup{font=footnotesize, width=0.894\textwidth}
    \caption{\textit{(a) Circuit we wish to simulate.} We consider a general quantum circuit which contains $M$ (controlled) Hamiltonian simulation blocks, which can each consist of different Hamiltonians and simulation times, whose sum is $T_1 + ... T_M = T$. \textit{(b) Randomized Extrapolation Trotterization.} A standard technique is to simulate each Hamiltonian simulation block with a product formula. If the Hamiltonians are identical, the optimal allocation of Trotter steps is to give each product formula the same Trotter step size (see Lemma \ref{lemma:optimal-trotter}). It turns out it can be very effective to sample Trotter step sizes according to a carefully defined distribution each circuit run, corresponding to a randomized compilation of an extrapolation. In this note we generalize analysis to show that this methodology gives a quasiprobability approximation of the output state -- thus, Randomized Extrapolation Trotterization can approximate output distributions of circuits, not just observables.} 
    \label{fig:schematic}
\end{figure}

Algorithmically, a simple \textit{randomized} compilation method presents itself (see Figure \ref{fig:schematic} for a schematic): sample according to the distribution $\{|b_i|/\sum_k|{b_k}|\}_i$ to obtain the index $j$; collect a single measurement statistic corresponding to $\Tr[\widetilde{\rho}(T,r_j) O]$;\footnote{That is, use the quantum circuit to generate one instance of the random variable whose expectation value is $\Tr[\widetilde{\rho}(T,r_j) O]$. For instance, if $O$ is Pauli-$Z$ on the first qubit, measure the first qubit in the computational basis and output $``1''$ upon receiving $``0''$ and output $``-1''$ upon receiving $``1''$.} record the output multiplied by the phase $b_j/|b_j|$ and factor $\sum_k|{b_k}|$; repeat and take the sample mean. To estimate any bounded observable, Trotter extrapolation uses $\OC((\log\log (1/\varepsilon)/ \varepsilon)^2)$ samples compared to $\OC(1/\varepsilon^2)$ samples for ordinary product formula simulation. Thus, Trotter extrapolation achieves exponential suppression of precision dependence in gate complexity, for a very mild $(\log\log (1/\varepsilon))^2$ multiplicative sample overhead. To obtain the above quoted results, the parameters $\{b_k, r_k\}_k$ satisfying Eq.~\eqref{eq:4} are chosen carefully according to a specific extrapolation schedule of \cite{low2019Multiproduct}. More generally, they can be chosen for any product formula, with any out-of-the-box extrapolation scheme satisfying generic properties,  and can be optimized by an end-user (see \cite[Theorem 5]{mazumder2026resource}). 

In prior work, the following additional results have been established:
\begin{itemize}
    \item In the same way that Eq.~\eqref{eq:1} naturally generalizes if $\widetilde{\rho}(T,r)$ is a circuit interleaved with multiple product formulae blocks---where $T$ becomes the total cumulative simulation time and $r$ becomes the total number of Trotter steps in the circuit---Trotter extrapolation also naturally generalizes to such circuits simulating multiple (controlled) time-evolution blocks with Eq.~\eqref{eq:4} unchanged \cite{chakraborty2025quantum}.\footnote{\cite{chakraborty2025quantum} does not explicitly state such a sharp result on $T$, but the sharpened dependence is encapsulated in our own result statement.} This opens up the application of Trotter extrapolation to observable estimation for any circuit which uses product formulae as a subroutine.
    \item The error on the time-evolution unitary itself can also be bounded $\left\| \sum_k b_k  P(T/r_k)^{r_k}  - e^{-iHT} \right\| \leq \varepsilon$ using the same choice of parameters as in Eq.~\eqref{eq:4} \cite{mazumder2026resource}.
    \item The quantity $\lcomm$ exploits similar ``commutator scaling" in dependence on Hamiltonian parameters to $\acomm$:
    \begin{itemize}
        \item When $\acomm^{(p+1)} = \OC(A^p)$ for some constant $A$, then $\lcomm^{1+1/p} = \OC((\acomm^{(p+1)})^{1/p})$ \cite{chakraborty2025quantum}.
        \item For $k$-local systems $\lcomm^{1+1/p} = \widetilde{O}((\acomm^{(p+1)})^{1/p})$ \cite{mizuta2026commutator, mazumder2026resource}.
    \end{itemize}
    \item The quantity $\lcomm$ can be suppressed when $H$ satisfies some symmetry \cite{mazumder2026resource}.
\end{itemize}

Overall, we see that there is a well-developed theory of Trotter extrapolation for time-evolved observables, and it inherits useful properties of $\acomm^{(p)}$ which are unique to product formulae approaches to Hamiltonian simulation. However, thus far, it has been unclear if it is possible to recover guarantees for generic sampling tasks.

\medskip

\textit{Main result.} In this note we generalize the analysis of Trotter extrapolation so that approximation guarantees can be placed on the output state itself, closing the gap in prior art. This allows us to give an algorithm to estimate the output distributions of product formula circuits and circuits containing product formula blocks, rather than just estimate observables. We remark that starting with unitary operator error bounds, one can also construct an algorithm for the same task using a Hadamard test---this is described in \cite[Section 4.6]{mazumder2026resource}. In contrast, our algorithm will require running only product formulae circuits---no external control elements nor ancillary qubits---and our multiplicative sample overhead will be quadratically smaller.

\algobox{
\begin{center}
    \textbf{New generalized result} \textit{(informal version of Theorem \ref{thm:main})}
\end{center}
Let $\rho(T)$ be an output state of a circuit with Hamiltonian simulation blocks of cumulative simulation time $T$ (see Figure \ref{fig:schematic}(a)). Let $\widetilde{\rho}(T,r)$ be the Trotterized simulation of the circuit using a symmetric product formula of (even) order $p$ and total circuit number of Trotter steps $r$. We have
    \begin{equation}
        \Big\| \sum_k b_k  \widetilde{\rho}(T,r_k)  - \rho(T)  \Big\|_1 \leq \varepsilon
    \end{equation}
    for the same choice of parameters in Eq.~\eqref{eq:4}.
}

This trace distance\footnote{Throughout we will colloquially use "trace distance" when discussing a Schatten-1 norm bound, ignoring the extra factor of $\frac{1}{2}$.} bound is analogous to Eq.~\eqref{eq:1}, and both encapsulates and extends the reach of prior analysis for Trotter extrapolation: it automatically implies the results of \cite{watson2024exponentiallyReducedTrotter, chakraborty2025quantum}, and further allows approximation of sampling statistics from $\rho(T)$. To spell this out concretely, let $\vec{P}$ be the output distribution of the circuit with probability elements $P_i=\bra{i}\rho(T) \ket{i}$. Using a vector Bernstein inequality, the above result implies that one can recover a quasi-distribution $\vec{Q}$ that satisfies
\begin{equation}
    \big\| \vec{Q} - \vec{P} \big\|_{\ell_2} \leq \varepsilon\,,\label{eq:distribution}
\end{equation}
using
\begin{equation}
     \text{\# samples} = O\left( \frac{(\log\log(1/\varepsilon))^2}{\varepsilon^2}\right)\,,\quad \text{\# gates per circuit} = O\left( \Gamma(\lcomm T)^{1+1/p} \log(1/\varepsilon) \right)\,,
\end{equation}
where for a Hamiltonian decomposed for Trotterization as $H=\sum_{\gamma=1}^{\Gamma} H_{\gamma}$ we count the gate complexity of implementing each $e^{-iH_{\gamma}t}$ as unit cost for any $t$. To obtain $\vec{Q}$, one simply has to sample Trotter circuits from the quasiprobability distribution and measure the output state in the computational basis.

We remark that the approximation of the true output distribution in $\ell_2$-norm is reflective of the statistical uncertainty in estimating a distribution from limited samples, and is present even if one had access to samples from the perfect distribution. That is, given samples from the perfect distribution, we obtain the same distribution estimation guarantee as in Eq.~\eqref{eq:distribution} with $\OC(1/\varepsilon^2)$ samples. Specifically, if the target distribution is strongly peaked, then the peak could be determined efficiently, but learning any generic distribution to small $\ell_1$-norm requires sample overhead scaling with the dimension of the system.

The remainder of this note is organized as follows. In Section~\ref{sec:definitions} we introduce the notation, product formula definitions, and circuit model. Section~\ref{sec:trotter-error} derives the Trotter error series for the circuit output state, and Section~\ref{sec:extrapolation} uses it to establish quasiprobability approximation guarantees for both the Low--Kliuchnikov--Wiebe schedule and general user-defined extrapolation schemes. Finally, Section~\ref{sec:algorithm} presents the randomized sampling algorithm and its complexity bounds, and Appendix~\ref{app:optimal-trotter} justifies our assumed allocation of Trotter steps across product formula blocks.

\section{Definitions and notation}\label{sec:definitions}

For vectors, we denote $\|\vec{v}\|_p$ as the $\ell_p$-norm.
For operators, we denote $\|H\|$ as the spectral norm and denote $\|H\|_p$ as the Schatten-$p$ norm. For superoperators, $\|E\|_{p\rightarrow q} :=\sup _{\|X\|_p \leq 1}\|E(X)\|_q$ denotes the induced $p \rightarrow q$ norm. For unitary operators $V$, we use calligraphic font to denote its corresponding channel $\VC(\cdot) := V(\cdot)V^{\dag}$.

\begin{definition}[Hamiltonian decomposition]\label{def:matrix}
We consider Hermitian matrices \( H \in \mathbb{C}^{2^n \times 2^n} \), expressed as a sum of \( \Gamma \) terms:
\begin{equation}\label{eq:matrix}
    H = \sum_{\gamma=1}^{\Gamma} H_\gamma\,,
\end{equation}
where we assume a cost model where the unitaries $\exp (-i H_{\gamma}t)$ are implementable for all $t$ in $\OC(1)$ gate depth for all $\gamma$.
We define \( \Lambda := \sum_{\gamma=1}^{\Gamma} \|H_\gamma\| \).
\end{definition}

In our work we consider general staged product formulae, which encompass Lie-Trotter and higher-order Suzuki formulas.

\begin{definition}[Staged Product Formula]\label{def:staged_pf}
Given decomposable Hamiltonian $H= \sum_{\gamma=1}^{\Gamma} H_{\gamma}$, a staged product formula \( P(t) \) of symmetry class $\sigma$ is a sequence of unitaries
\begin{equation}\label{eq:staged_product_formula}
P(t) := \prod_{\upsilon=1}^{\Upsilon} \prod_{\gamma=1}^{\Gamma} e^{-i t \, a_{(\upsilon, \gamma)} \, H_{\pi_{\upsilon}(\gamma)}},
\end{equation}
where:
\begin{itemize}
  \item \( \Upsilon \in \mathbb{Z}^+ \) is the number of \emph{stages},
  \item \( a_{(\upsilon, \gamma)} \in \mathbb{R} \) are real-valued \emph{coefficients},
  \item \( \pi_\upsilon\) are {permutations} on the $\Gamma$ constituent terms of $H$,
  \item $\sigma$ is the symmetry class where $\sigma=2$ if $P(t)^{-1} = P(-t)$, or $\sigma=1$ otherwise
\end{itemize}
We denote $a_\mathrm{max} \coloneqq \max_{\upsilon,\gamma} |{a_{(\upsilon,\gamma)}}|$. We denote $\PC(t)(.) := P(t)(\cdot)P(t)^{\dag}$ as the corresponding channel
\end{definition}

The order of a product formula denotes how well it approximates \( e^{-iHt} \) in the small-time limit. Specifically, a product formula is defined to be of order \( p \in \mathbb{Z}_+ \) if it satisfies
\begin{equation}\label{eq:product_formula_error}
\|P_p(t) - e^{-iHt}\| = \OC(|t|^{p+1}) \quad \text{as } t \to 0\,,
\end{equation}
where we write a subscript $p$ to emphasize the order of the product formula and drop it when clear from context.
When using product formulae for Hamiltonian simulation of some target time $T$, it is common to divide $T$ into $r$ equal pieces, so that 
\begin{equation}
    P(T/r)^r \approx e^{-iHT}\,,
\end{equation}
where the error in approximation for a $p$-th order formula is $\OC(T^{p+1}/r^p)$ and thus controllable by setting a large enough $r$. We refer to $r$ throughout as the \textit{Trotter step number}, and we will frequently use its inverse which we denote as $s=1/r$. It will be useful to consider the effective Hamiltonian $\Heff$ that generates the product formula, defined by the relation
\begin{align}\label{eq:effective-hamiltonian}
        P(t) = e^{-it\Heff(t)}\,.
\end{align}

Generically, the gate complexity of algorithms for time evolution depends on $\Lambda$, which can be large for many models of physical systems. However, as seen in Eq.~\eqref{eq:1}, the complexity of $p$-th order product formulae can be shown to scale with a refined quantity $(\acomm^{(p+1)})^{1/p}$, which can be much smaller for models of physical systems \cite{childs2021TheoryTrotter}, and we define this below.

\begin{definition}[Commutator factor]\label{def:acomm}
Given the decomposition \( H = \sum_{\gamma=1}^{\Gamma} H_\gamma \), define the \(j\)-th order commutator factor
\begin{equation}
    \alpha_{\mathrm{comm}}^{(j)} 
:= 
\sum_{\gamma_1, \dots, \gamma_j = 1}^{\Gamma} \left\|
\left[H_{\gamma_{1}}, \ccdots\left[H_{\gamma_{j-1}}, H_{\gamma_j}\right]\right] \right\|,
\end{equation}
that is, the sum over norms of each \(j\)-fold nested commutator of constituent matrix terms \(H_\gamma\).
\end{definition}

Now we define the circuit we wish to simulate. 

\begin{definition}[Circuit with time evolution blocks]\label{def:circuit}
Denote $W$ as the circuit 
\begin{equation}
    W = V_M e^{-iT_M H^{(M)}} \ccdots V_1 e^{-iT_1 H^{(1)}} V_0\,,
\end{equation}
for unitaries $V_0, V_1, \ccdots, V_M$, Hamiltonians $H^{(1)}, \ccdots, H^{(M)}$, and times $T_1, \ccdots, T_M$.
Further, given total number of Trotter steps $1/s$, consider the Trotterized circuit
\begin{equation}
    \widetilde{W}_s = V_M (P^{(M)}(sT))^{T_M/sT} \ccdots V_1 (P^{(1)}(sT))^{T_1/sT} V_0\,,
\end{equation}
where each time-evolution block has been replaced by a product formula and we have denoted $T := \sum_a T_a$.
We denote ${\WC}$ and $\widetilde{\WC}_s$ as the corresponding channels.
Given extrapolation parameters $\{s_k,b_k\}_{k=1}^m$, we define the extrapolated circuit as the map
\begin{equation}
    \widetilde{\WC}_{\vec{s},\vec{b}} = \sum_{k=1}^m b_k \widetilde{\WC}_{s_k}\,.
\end{equation}
Our circuits will be characterized by $\ahcomm^{(p)} := \max_{a \in [M]} \acomma^{(p)}$. We assume $V_0, V_1, \ccdots V_M$ are efficiently implementable and have unit gate depth cost.
\end{definition}

This is essentially the same setup as the one presented in \cite{chakraborty2025quantum}, except with a refined allocation of Trotter steps to each time evolution---it turns out such allocation minimizes Trotter error under the assumption the Hamiltonians are the same (see Lemma \ref{lemma:optimal-trotter}). Importantly, rather than considering a quasiprobability approximation of each Hamiltonian evolution separately (which would lead to exponential sample overhead), we consider a quasiprobability distribution over \textit{full circuits}, where each Hamiltonian evolution block is replaced with a product formulae of the same step size. Finally, we note that this circuit definition contains within it the ability to perform controlled time evolution as any Hamiltonian $H$ can be made into a controlled Hamiltonian with an embedding into a larger Hamiltonian with use of an ancillary register as $(I\otimes H + Z\otimes H)/2$. 

\section{Trotter error}\label{sec:trotter-error}

Here we derive expressions for the error operator of a simulated time-evolved state via product formulae. This will be used to construct and analyze the quasiprobability distribution. First, we quote a lemma on the error expansion for the effective Hamiltonian of a product formula.

\begin{lemma}[Effective Hamiltonian Error Series]\label{lem:hamiltonian-error-series}\cite[Lemmas 1 and 2]{watson2024exponentiallyReducedTrotter}
    Let $P_p(t)$ be a staged $p$-th-order product formula with coefficients $a_{(\upsilon,\gamma)}$ for a Hamiltonian $H = \sum_{\gamma=1}^{\Gamma} H_\gamma$ with Hermitian constituent terms $H_\gamma$. Let $t\in\mathbb{R}$, and suppose that there exists a $J\in \mathbb{Z}_+$ and $C\in\mathbb{R}_+$ such that $\sup_{j\geq J} \acomm^{(j)}\left(a_\mathrm{max}\Upsilon |t|\right)^j\leq C$, 
    with $a_\mathrm{max} \coloneqq \max_{\upsilon,\gamma} |a_{(\upsilon,\gamma)}|$.
    Then there exists a Hermitian effective Hamiltonian $\Heff(t)$ (analytic near $t=0$ with $\Heff(0)=H$) satisfying $P_p(t) = e^{-it\Heff(t)}$ that can be written as a convergent series
    \begin{align*}
        \Heff(t) = H + \sum_{j \in \sigma \mathbb{Z} \geq p}E_{j+1} t^j\,,
    \end{align*}
    where $\sigma \in \{1,2\}$ denotes the symmetry class of the product formula and each $E_j$ is Hermitian and takes the form
    \begin{equation}
        E_j = \sum_{\vec{\gamma} \in J} b_{\vec{\gamma}} 
        \left[H_{\gamma_{1}}, \ccdots\left[H_{\gamma_{j-1}}, H_{\gamma_j}\right]\right] \,,
    \end{equation}
    for some coefficients $b_{\vec{\gamma}}$ and index set $J$ such that
    \begin{align*}
        \norm{E_j} \leq \sum_{\vec{\gamma} \in J} |b_{\vec{\gamma}}| \cdot \big\|[H_{\gamma_1}, ..., H_{\gamma_j}]\big\| \leq  \frac{(a_\mathrm{max}\Upsilon)^j}{j^2}\acomm^{(j)}.
    \end{align*}
\end{lemma}

Our main technical observation is that previous ideas that were used for Heisenberg-evolved observables \cite{watson2024exponentiallyReducedTrotter, chakraborty2025quantum} actually allow us to write an error series for time evolved states.

\begin{lemma}[Error series in output state]\label{lem:state-error-series}
    Subsume the setting of Lemma \ref{lem:hamiltonian-error-series}. Consider the circuits in Definition \ref{def:circuit} where $\WC$ is a sequence of unitary evolutions interleaved with time evolutions of specified Hamiltonians evolved for total cumulative time $T$, and $\widetilde{\WC}_s$ is the Trotterized circuit where each time evolution has been replaced with a product formula, each using Trotter step size $sT$. Then, for any input state $\rho$ we have 
    \begin{equation}\label{eq:error-series}
        \widetilde{\WC}_s(\rho) =\WC(\rho) +\sum_{j \in \sigma \mathbb{Z}_{+} \geq p} s^j \FC_{j+1}(T)(\rho)\,,
    \end{equation}
    where $\FC_{j+1}(T)$ is a superoperator such that
    \begin{equation}
        \| \FC_{j+1}(T)(\rho)\|_{1} \leq  \sum_{\ell=1}^{\lfloor j / p\rfloor} \frac{\left(a_{\max } \Upsilon \lcomm T\right)^{j+\ell}}{\ell!}\,,
    \end{equation}
    where we have defined
    \begin{equation}\label{eq:lcomm}
        \lcomm:= \sup _{\substack{j \in \sigma \mathbb{Z}_{+} \geq p \\ 1 \leq l \leq \lfloor j/p \rfloor}}\lambda_{j, l}\,, \qquad
        \lambda_{j, l}:=\bigg(\sum_{\substack{j_1 \ldots j_{\ell} \in \sigma \mathbb{Z}_{+} \geq p \\ j_1+\ccdots+j_{\ell}=j}} \prod_{\kappa=1}^{\ell} \frac{2 \ahcomm^{\left(j_\kappa+1\right)}}{\left(j_\kappa+1\right)^2}\bigg)^{1 /(j+l)}\,.
    \end{equation}
\end{lemma}

\begin{proof}
We start by rescaling all Hamiltonians so that they are each evolved for time 1. That is, we denote $G^{(a)} = H^{(a)}T_a$ for each $a \in [M]$. The $j$-th order commutator factors are then each simply rescaled by $(T_a)^j$. Further, we absorb surrounding unitaries into the Hamiltonians by denoting $\overline{G}^{(a)} = V_{0}^{\dag}\ccdots V_{a-1}^{\dag} G^{(a)} V_{a-1}\ccdots V_0 =: \myvec{\VC}_{a-1}^{\dag}(G^{(a)})$ . As this is a unitary conjugation, commutator factors are preserved for each $G^{(a)}$. We can then write our target unitary in this new notation as 
\begin{equation}
    W = V_{M}\ccdots V_0\ e^{-i \overline{G}^{(M)}} \ccdots e^{-i \overline{G}^{(1)}}\,.
\end{equation}

Now let us describe the multiple time evolutions in our circuit $e^{-i \overline{G}^{(M)}} \ccdots e^{-i \overline{G}^{(1)}}$ as the evolution of a time-dependent Hamiltonian, evolved for time $M$. By denoting a layer counter $a(t):= 1+ \lfloor t \rfloor$ for $0 \leq t < M$, with $a(M) = M$, we have
\begin{align}
    \text{ideal Hamiltonian:}\; \overline{G}^{(a(t))}\,, \quad \text{Trotterized Hamiltonian:}\; \overline{G}_{\textrm{eff}}^{(a(t))}\!(s)
\end{align}
where $\overline{G}_{\textrm{eff}}^{(a)}(s) = T_a  \overrightarrow{\VC}_{a-1}^{\dag}( \Heff^{(a)}(sT) ) = T_a\, \overrightarrow{\VC}_{a-1}^{\dag} \big(H^{(a)} + \sum_{j }E^{(a)}_{j+1} (sT)^j \big)$. Let us denote the difference between their corresponding instantaneous generators\footnote{For a (piecewise) time-differentiable unitary $U(t)$, we define the instantaneous generator as the unique operator $G(t)$ that satisfies $\frac{d U(t)}{d t}:=-i G(t) U(t)$.} as
\begin{align}
    \Delta_s(t)(\cdot):= -i[\big(\overline{G}_{\textrm{eff}}^{(a(t))}\!(s) - \overline{G}^{(a(t))}\big), \cdot] 
    &=  -iT_{a(t)} \sum_{j } (sT)^j [\overrightarrow{\VC}_{a(t)-1}^{\dag}(E^{({a(t)})}_{j+1}) , \cdot] \nonumber\\ 
    &= \sum_{j }s^j  \Delta_{s,j+1}(t)(\cdot) \,, \label{eq:delta}
\end{align}
where we have denoted $\Delta_{s,j+1}(t)(\cdot): = -iT_{a(t)} T^j [\overrightarrow{\VC}_{a(t)-1}^{\dag}(E^{({a(t)})}_{j+1}) , \cdot]$ as the contribution to the difference of order $j+1$.
Our final simplifying notation will be to denote $\UC(t,u)$ and $\widetilde{\UC}_s(t,u)$ as the unitary propagators for the Hamiltonians 
$\overline{G}^{(a(t))}$ and $\overline{G}_{\textrm{eff}}^{(a(t))}\!(s)$
respectively from time $u$ to $t$, such that if $0\leq u \leq t \leq M$ and $a(u) = a(t)$ (that is, we consider time evolution within one of the $M$ layers) we have
\begin{align}
\UC(t, u)(\cdot) =e^{-i(t-u) \overline{G}^{(a(t))}} (\cdot) e^{i(t-u) \overline{G}^{(a(t))}} \,,\quad
\widetilde{\UC}_s(t, u)(\cdot) =e^{-i(t-u) \overline{G}_{\textrm{eff}}^{(a(t))}(s) } (\cdot) e^{i(t-u) \overline{G}_{\textrm{eff}}^{(a(t))}(s)}\,,   
\end{align}
and in this notation the full circuit evolution and Trotterized evolution can be respectively written as $\WC = \overrightarrow{\VC}_{M} \circ \UC(M,0)$ and $\widetilde{\WC}_s = \overrightarrow{\VC}_{M} \circ \widetilde{\UC}_s(M,0)$ respectively.

\medskip

Now let's compute. The time-dependent variation of parameters formula gives 
\begin{equation}
    \widetilde{\UC}_s(M, 0)-\UC(M, 0)=\int_0^M \UC(M, t_1) \circ \Delta_s(t_1) \circ \widetilde{\UC}_s(t_1, 0) d t_1\,.
\end{equation}
Using the variation of parameters formula a second time gives 
\begin{align}
    \widetilde{\UC}_s(M, 0)-\UC(M, 0)&= \int_0^M \UC(M, t_1) \circ \Delta_s(t_1) \circ \UC(t_1, 0) d t_1 + \nonumber \\
    &\quad+ \int_0^M \int_0^{t_1} \UC(M, t_1) \circ \Delta_s(t_1) \circ \UC(t_1, t_2) \circ \Delta_s(t_2) \circ \widetilde{\UC}_s(t_2, 0) d t_1 dt_2\,. 
\end{align}
If we iterate and apply the variation of parameters formula $K$ times, we have 
\begin{align}
    \widetilde{\UC}_s(M, 0)-\UC(M, 0)&= \sum_{\ell=1}^{K-1} \int_0^M\ccdots \int^{t_{\ell-1}}_0 \UC(M, t_1) \circ \Delta_s(t_1) \circ \UC(t_1, t_2) \ccdots \Delta_s(t_{\ell}) \circ \UC(t_{\ell}, 0)  d \vec{t} + \nonumber \\
    &\quad + \int_0^M\ccdots \int^{t_{K-1}}_0 \UC(M, t_1) \circ \Delta_s(t_1) \circ \UC(t_1, t_2) \ccdots \Delta_s(t_{K}) \circ \widetilde{\UC}_s(t_{K}, 0)  d \vec{t} \,.
\end{align}
The final superoperator has induced Schatten-1 norm upper bounded by
\begin{equation}
    (\max_k \norm{\Delta_{s}(t_k)}_{1\rightarrow 1})^K \int_0^M\ccdots \int^{t_{K-1}}_0 d\vec{t} = \big(\max_k \norm{\Delta_{s}(t_k)}_{1\rightarrow 1}\big)^K \frac{M^K}{K!}\,,
\end{equation}
where we have used submultiplicativity, and the fact that $\norm{\UC(t_1, t_2)}_{1 \rightarrow 1} = \norm{\widetilde{\UC}(t_1, t_2)}_{1 \rightarrow 1} = 1$  for all $t_1,t_2$ due to unitarity. This upper bound goes to zero for $K \rightarrow \infty$ and we take this limit to write
\begin{equation}
    \widetilde{\UC}_s(M, 0)-\UC(M, 0)= \sum_{j \in \sigma \mathbb{Z}_+} s^j \FC'_{j+1}
\end{equation}
where we have denoted the superoperator
\begin{equation}
    \FC'_{j+1} = \sum_{\ell=1}^{\lfloor j/p \rfloor } \sum_{\substack{j_1 \ldots j_{\ell} \in \sigma \mathbb{Z}_{+} \geq p; \\ j_1+\ccdots+j_{\ell}=j}} \int_0^M\ccdots \int^{t_{\ell-1}}_0 \UC(M, t_1) \circ \Delta_{s,j_1+1}(t_1) \circ \UC(t_1, t_2) \ccdots \Delta_{s,j_{\ell}+1}(t_{\ell}) \circ \UC(t_{\ell}, t_0)  d \vec{t}\,.
\end{equation}
This has induced Schatten-$1$ norm 
\begin{align}
    \|\FC'_{j+1}\|_{1\rightarrow 1} &\leq \sum_{\ell=1}^{\lfloor j/p \rfloor } \sum_{\substack{j_1 \ldots j_{\ell} \in \sigma \mathbb{Z}_{+} \geq p; \\ j_1+\ccdots+j_{\ell}=j}} \int_0^M\ccdots \int^{t_{\ell-1}}_0 \ \prod_{\kappa=1}^{\ell}\ \norm{\Delta_{s,j_{\kappa}+1}(t_{\kappa})}_{1\rightarrow 1} d\vec{t}\\ 
    &= \sum_{\ell=1}^{\lfloor j/p \rfloor } \sum_{\substack{j_1 \ldots j_{\ell} \in \sigma \mathbb{Z}_{+} \geq p; \\ j_1+\ccdots+j_{\ell}=j}} \ \prod_{\kappa'=1}^{\ell}\  T^{j_{\kappa'}}  \int_0^M\ccdots \int^{t_{\ell-1}}_0 \prod_{\kappa=1}^{\ell} T_{a(t_{\kappa})} \norm{[\overrightarrow{\VC}_{a(t_{\kappa})-1}^{\dag}(E^{({a(t_{\kappa})})}_{j_{\kappa}+1}),\cdot]}_{1\rightarrow 1} d\vec{t} \\
    &\leq \sum_{\ell=1}^{\lfloor j/p \rfloor } \sum_{\substack{j_1 \ldots j_{\ell} \in \sigma \mathbb{Z}_{+} \geq p; \\ j_1+\ccdots+j_{\ell}=j}} \ \prod_{\kappa'=1}^{\ell}\  2 T^{j_{\kappa'}}  \int_0^M\ccdots \int^{t_{\ell-1}}_0 \prod_{\kappa=1}^{\ell} T_{a(t_{\kappa})} \norm{E^{({a(t_{\kappa})})}_{j_{\kappa}+1}}_{\infty}\ d\vec{t} \\
    &\leq \sum_{\ell=1}^{\lfloor j/p \rfloor } \sum_{\substack{j_1 \ldots j_{\ell} \in \sigma \mathbb{Z}_{+} \geq p; \\ j_1+\ccdots+j_{\ell}=j}} \ \prod_{\kappa'=1}^{\ell}\  2T^{j_{\kappa'}}  \int_0^M\ccdots \int^{t_{\ell-1}}_0 \prod_{\kappa=1}^{\ell} T_{a(t_{\kappa})} \frac{(a_\mathrm{max}\Upsilon)^{j_{\kappa}+1}}{(j_{\kappa}+1)^2}\acommatk^{(j_{\kappa}+1)} d\vec{t} \\
    &\leq \sum_{\ell=1}^{\lfloor j/p \rfloor } \sum_{\substack{j_1 \ldots j_{\ell} \in \sigma \mathbb{Z}_{+} \geq p; \\ j_1+\ccdots+j_{\ell}=j}} \ \prod_{\kappa'=1}^{\ell}\  2T^{j_{\kappa'}} \frac{(a_\mathrm{max}\Upsilon)^{j_{\kappa'}+1}}{(j_{\kappa'}+1)^2}\ahcomm^{(j_{\kappa'}+1)} \int_0^M\ccdots \int^{t_{\ell-1}}_0 \prod_{\kappa=1}^{\ell} T_{a(t_{\kappa})}  d\vec{t} \\
    &= \sum_{\ell=1}^{\lfloor j/p \rfloor } \sum_{\substack{j_1 \ldots j_{\ell} \in \sigma \mathbb{Z}_{+} \geq p; \\ j_1+\ccdots+j_{\ell}=j}} \frac{T^{\ell}}{\ell!}\ \prod_{\kappa=1}^{\ell}\ 2 T^{j_{\kappa}} \frac{(a_\mathrm{max}\Upsilon)^{j_{\kappa}+1}}{(j_{\kappa}+1)^2}\ahcomm^{(j_{\kappa}+1)}  \\ 
    &= \left(a_{\max } \Upsilon T\right)^j \sum_{\ell=1}^{\lfloor j / p\rfloor} \frac{\left(a_{\max } \Upsilon T\right)^{\ell}}{\ell!} \sum_{\substack{j_1 \ldots j_{\ell} \in \sigma \mathbb{Z}_{+} \geq p \\ j_1+\ccdots+j_{\ell}=j}}\left( \prod_{\kappa=1}^{\ell}  \frac{2\ahcomm^{\left(j_\kappa+1\right)}}{\left(j_\kappa+1\right)^2}\right) 
\end{align}
where the first inequality is a triangle inequality, in the second line we take out a constant factor from the integrand, in the third line we use the fact that $\|[X, \cdot]\|_{q \rightarrow q} \leq 2 \|X\|$, in the fourth line we use Lemma \ref{lem:hamiltonian-error-series}, in the fifth line we introduce the maximum commutator factor (of Definition \ref{def:circuit}) which is layer-independent, in the sixth line we use the fact that $\int_0^M\ccdots \int^{t_{\ell-1}}_0 \prod_{\kappa=1}^{\ell} T_{a(t_{\kappa})} d\vec{t} = \frac{1}{\ell!}\prod_{\kappa=1}^{\ell} \int_0^M  T_{a(t_{\kappa})} dt_k = \frac{T^{\ell}}{\ell!}$ and the unitary invariance of Schatten norms,  and final line is a rearrangement of terms. The proof is completed by noting that $\FC_{j+1} = \overrightarrow{\VC}_M \circ \FC'_{j+1}$ and again the unitary invariance of Schatten norms.
\end{proof}

\section{Quasiprobability approximation to output state}\label{sec:extrapolation}

We can now write a quasiprobability approximation to the output state, with approximation characterized by trace distance. Each realization of the quasiprobability distribution is a circuit containing product formulae of a particular step size. It will turn out the maximum Trotter step number in the quasiprobability distribution to reach a desired target error is smaller than the number obtainable from bounds on a single product formula.

From this point, the math is essentially identical to that in \cite{watson2024exponentiallyReducedTrotter, chakraborty2025quantum, mazumder2026resource}---the key idea is that as we have a convergent error series of the output state, the extrapolation removes the first $\OC(m-1)$ terms in the series, and the remaining tail can be bounded.

\begin{lemma}[Extrapolation error on time-evolved state]\label{lemma:error-bound}
    Let $P_p(t)$ be a staged $p$-th order product formula of symmetry class $\sigma$. Consider the circuit in Definition \ref{def:circuit}. Take any extrapolation parameters $\{s_k,b_k\}_{k=1}^m$ ($m \in \mathbb{Z}_+$, $s_k > 0$, $b_k \in \mathbb{R}$ or $\mathbb{C}$) satisfying $\sum_{k=1}^m b_k = 1$ and cancelling the powers $s^\sigma, s^{\sigma 2}, \ldots, s^{\sigma(m-1)}$, where the largest inverse Trotter step number satisfies $s_{\max} (a_{\max } \Upsilon \lcomm T)^{1+1/p}\leq 1/2$. Consider the quasiprobability distribution over Trotter circuits
    $\widetilde{\WC}_{\vec{s},\vec{b}} = \sum_{k=1}^m b_k \widetilde{\WC}_{s_k}$. Then, the error in the output state of the Trotter extrapolation circuit satisfies
    \begin{equation}
    \| \widetilde{\WC}_{\vec{s},\vec{b}} (\rho) - \WC(\rho) \|_1 \leq 4 \|\vec{b}\|_{\ell_1} s_{\max}^{\sigma m}  \left( \max \{1, a_{\max } \Upsilon \lcomm T\}  \right)^{\sigma m (1+1/p)}\,,
    \end{equation}
    where $\lcomm$ is defined in Eq.~\eqref{eq:lcomm}.
\end{lemma}

\begin{proof}[Proof summary]
The steps of this proof are the same as those used in prior works \cite{watson2024exponentiallyReducedTrotter, chakraborty2025quantum, mazumder2026resource} (e.g. see \cite[Lemma 14]{mazumder2026resource}), but we summarize them here for a self-contained narrative. Eq.~\eqref{eq:error-series} gives an error series in small parameter $s$. By definition, the extrapolation $\{s_k,b_k\}_k$ cancels the first $(m-1)$ order terms in the series (including those terms which are zero). This leaves us with remainder error 
\begin{equation}
    \| \widetilde{\WC}_{\vec{s},\vec{b}} (\rho) - \WC(\rho) \|_1 \leq \sum_{k=1}^m |b_k| \sum_{j \in \sigma \mathbb{Z}_{+} \geq \sigma m} s_k^j \sum_{\ell=1}^{\lfloor j / p\rfloor} \frac{\left(a_{\max } \Upsilon \lcomm T\right)^{j+\ell}}{\ell!}
\end{equation}
The innermost sum can be loosely upper-bounded by $(e-1)\left(a_{\max } \Upsilon \lcomm T\right)^{j(1+1/p)}$, and the second innermost sum can be bounded by a geometric series under our assumption on $s_{\max}$. 
\end{proof}

We note that the error is amplified by $\|\vec{b}\|_{\ell_1}$, which we call the condition number. Now, we use the fact that very well-conditioned extrapolation schemes exist. \cite{low2019Multiproduct} (see also exposition in Lemma 5 in \cite{watson2024exponentiallyReducedTrotter}) gives an extrapolation scheme for which $\|\vec{b}\|_{\ell_1}=\OC(\log m)$. The choice of $m=\OC(\log (1/\varepsilon))$ gives the following result.

\begin{theorem}[Well-conditioned state extrapolation]\label{thm:main}
    Take the well-conditioned extrapolation schedule of \cite{low2019Multiproduct}. For any symmetric staged product formula ($\sigma = 2$) of (even) order $p$, we have
    \begin{equation}
        \| \widetilde{\WC}_{\vec{s},\vec{b}} (\rho) - \WC(\rho) \|_1 \leq \varepsilon
    \end{equation}
    where each circuit using number of Trotter steps no more than 
    \begin{equation}
        r_{\max} =O\!\left(\left(a_{\max } \Upsilon \lcomm T\right)^{(1+1 / p)} \log (1 / \varepsilon)\right)\,.
    \end{equation}
\end{theorem}

We can also write a bound on the Trotter step number for a generic class of extrapolation schemes, which has a strong bound on the inverse precision $\varepsilon^{-1}$ which depends on the number of extrapolation points used.

\begin{theorem}[User-defined extrapolation]\label{thm:user-defined}
    Take any $m$-term extrapolation schedule $\{(s_k, b_k)\}_{k=1}^m$ of inverse Trotter step sizes $s_k=s/q_k$, which cancels the powers $\{{p}, {p +\sigma}, \ldots, {p+(m-2)\sigma}\}$. We have
    \begin{equation}
        \| \widetilde{\WC}_{\vec{s},\vec{b}} (\rho) - \WC(\rho) \|_1 \leq \varepsilon
    \end{equation}
    where each circuit using number of Trotter steps no more than 
    \begin{equation}
        r_{\max} = q_m \left\lceil \frac{1}{q_1} \left(a_{\max } \Upsilon \lcomm T\right)^{1+1/p} \left(\frac{4\|\vec{b}\|_{\ell_1}}{\varepsilon}\right)^{\frac{1}{\sigma (m-1) + p}}\right\rceil\,.
    \end{equation}
\end{theorem}

\begin{proof}[Proof summary]
    As we are now considering an extrapolation schedule which uses information that the error series starts at first non-zero power $p$, the analysis needs to be slightly modified from that of Lemma \ref{lemma:error-bound} and Theorem \ref{thm:main}. The steps are entirely analogous to those in \cite[Lemma 16]{mazumder2026resource} and we refer the reader there for the full calculation.
\end{proof}

We note that this is an expression that an end user can optimize in choosing their own extrapolation schedule, whether the objective is (e.g.) condition number, Trotter steps per sample, or total number of Trotter steps across all samples.

\section{Algorithm}\label{sec:algorithm}

Now that we are equipped with trace norm bounds, we can place estimation guarantees on output distributions of our circuit.
Let $\vec{P}$ be the output probability distribution corresponding to sampling the target state $\WC(\rho)$ in the computational basis. Then it is possible to obtain a quasi-distribution $\vec{Q}$ which satisfies $\|\vec{Q}-\vec{P}\|_{\ell_2}  \leq \varepsilon$ using $\OC(\|\vec{b}\|_{\ell_1}^2/\varepsilon^2)$ samples. The algorithm is very simple, and essentially the same as the one for estimating observables, so we unify the description in the following box:

\algobox{
\begin{center}
    \textbf{Algorithm for randomized Trotter extrapolation}
\end{center}
\vspace{0.5em}
\textit{Inputs: a staged product formula, extrapolation scheme $\{b_k, r_k\}$, circuit to simulate $\WC(\rho)$.}
\begin{enumerate}
    \item Sample the quasiprobability distribution $\{|q_i|/\sum_k|{b_k}|\}_i$ $\rightarrow$ obtain the index $j$
    \item Run circuit corresponding to $\widetilde{\rho}(T,r_j)$ and collect a single measurement statistic:
    \begin{itemize}
        \item for distribution estimation, measure in the computational basis to obtain a bitstring.
        \item for observable estimation, perform measurement(s) corresponding to observable.
    \end{itemize}
    \item Record the measurement result multiplied by the phase $b_j/|b_j|$ and factor $\|\vec{b}\|_{\ell_1}$
\end{enumerate}
Repeat $C_{\mathrm{sample}}$ times and take the sample mean.
}

Further, the resources required for distribution estimation are also the same as that for observable estimation.

\begin{theorem}[Complexity of randomized Trotter extrapolation]\label{thm:algorithm}
    Using the above algorithm with a symmetric staged product formula ($\sigma = 2$) of (even) order $p$ and the Low-Kliuchnikov-Wiebe extrapolation scheme, we return a $\vec{Q}$ which satisfies $\|\vec{P}-\vec{Q}\|_{\ell_2}  \leq \varepsilon$, or an $\varepsilon$-additive approximation to any bounded observable $\|O\|=\OC(1)$, each with success probability at least $(1-\delta)$ using gate depth
    \begin{equation}
        C_{\mathrm{gate}} = \OC\left( \Gamma \Upsilon \left(a_{\max } \Upsilon \lcomm T\right)^{1+1/p}\log(1/\varepsilon) \right)\,,
    \end{equation}
    and number of samples
    \begin{equation}
        C_{\mathrm{sample}} = \OC\left( \frac{(\log\log(1/\varepsilon))^2}{\varepsilon^2} \log\left(1/\delta \right) \right)\,.
    \end{equation}
\end{theorem}

\begin{proof}
We will provide the proof for distribution estimation only as the proof for observable estimation proceeds very similarly and can essentially be found (without the randomization loop) in \cite{watson2024exponentiallyReducedTrotter, chakraborty2025quantum}.
Approximate correctness is simple to check: each repetition in the algorithm upon receiving bitstring $\ket{i}$ we output a vector-valued random variable $\vec{Q}_{j,i} = \frac{b_j}{|b_j|} \|\vec{b}\|_{\ell_1} \ket{i}$, which is a phased and rescaled bitstring, with expectation value
\begin{align}
    \mathbb{E}_{j,i}\big[\vec{Q}_{j,i}\big] &= \sum_j \frac{|b_j|}{\|\vec{b}\|_{\ell_1}} \cdot  \frac{b_j}{|b_j|} \|\vec{b}\|_{\ell_1} \sum_i \ket{i}\! \bra{i} \widetilde{\WC}_{s_j} (\rho) \ket{i} \\ 
    &= \sum_j b_j \sum_i \ket{i}\! \bra{i} \widetilde{\WC}_{s_j} (\rho) \ket{i} \\
    &=  \sum_i \ket{i}\! \bra{i} \widetilde{\WC}_{\vec{s},\vec{b}} (\rho) \ket{i}
\end{align}
where $\mathbb{E}_i$ is the expectation value over quantum circuit outcomes. $\sum_i \ket{i}\! \bra{i} \widetilde{\WC}_{\vec{s},\vec{b}} (\rho) \ket{i}$ is exactly the (quasi)-measurement  distribution of the operator $\widetilde{\WC}_{\vec{s}, \vec{b}}(\rho)$ in the computational basis. If we use any symmetric product formula and the well-conditioned extrapolation scheme of Low-Kliuchnikov-Wiebe, Theorem \ref{thm:main} ensures this quasi-distribution is no further than $\varepsilon$ in trace distance from $\vec{P}$ if Trotter step numbers are $\OC(\left(a_{\max } \Upsilon \lcomm T\right)^{1+1/p}\log(1/\varepsilon) )$, which corresponds to our desired quoted gate depth.

To see how many samples we need, we note that our random variable has bounded size
\begin{equation}
    \| \vec{Q}_{j,i}\|_{\ell_2} \leq \| \vec{b}\|_{\ell_1} \,,
\end{equation}
and thus the stated sample complexity is guaranteed with a vector Bernstein inequality and using the fact that the Low-Kliuchnikov-Wiebe extrapolation schedule gives $\|\vec{b}\|_{\ell_1}=\OC(\log \log 1/\varepsilon)$.

Finally, the gate complexity and sample complexity are unchanged by asking that extrapolated Trotter error and statistical error are both set to be $\varepsilon/2$ rather than $\varepsilon$.
\end{proof}

\section*{AI use statement}

GPT-6 Astra contributed an important sharpening of Lemma \ref{lem:state-error-series} to remove a rank-dependent factor. The manuscript was wholly written by the authors with LLMs only used to identify typos.

\appendix

\section{Optimal distribution of Trotter steps}\label{app:optimal-trotter}

\begin{lemma}[Optimal allocation of Trotter steps]\label{lemma:optimal-trotter}
Consider the circuit in Definition \ref{def:circuit} with the unitaries $V_0,...,V_M$ with the simplification that $H^{(1)}= \cdots H^{(M)} = H$ are the same Hamiltonian, simulated for different times $T_1,...,T_M$. Use any fixed $p$-th order Trotter formula to simulate the time evolutions, with respective number of Trotter steps $r_1,...,r_M$. Then, through standard Trotter error bounds, the total error is upper bounded by $C_p \sum_a (T_a^{p+1} /r_a^p) $ for some $C_p$ which does not depend on time or Trotter step number. For any fixed total Trotter step number budget $r = \sum_a r_a$, this bound has minimum value $\varepsilon^* = C_p T^{p+1}/r^p$ minimized by the choice $r^*_a = rT_a/T$.
\end{lemma}

\begin{proof}
We have 
\begin{align}
    T = \sum_a  \left(\frac{T_a^{p+1}}{r_a^{p}}\right)^{1/(p+1)} r_a^{p/(p+1)}  \leq \left(\sum_a  \frac{T_a^{p+1}}{r_a^{p}}\right)^{1/(p+1)} r^{p/(p+1)}\,,
\end{align}
where the equality is a resolution of identity using the fact that  $T:=\sum_a T_a$, and the inequality is due to  H\"older inequality. Thus, 
\begin{equation}
    C_p \sum_a (T_a^{p+1} /r_a^p) \geq C_p T^{p+1}/r^{p}\,.
\end{equation}
We can check this lower bound is saturated by the quoted choice of $r_a=r^*_a$.
\end{proof}

\printbibliography

@preamble{ "\newcommand{\lName}{0}" }

@preamble{ "\newcommand{\arxiv}[1]{arXiv:\href{https://arxiv.org/abs/#1}{\ttfamily{#1}}\removefirstdot}" }

@preamble{ "\newcommand{\arXiv}[1]{arXiv:\href{https://arxiv.org/abs/#1}{\ttfamily{#1}}\removefirstdot}" }

@preamble{ "\newcommand{\iacr}[1]{ePrint:\href{https://eprint.iacr.org/#1}{\ttfamily{#1}}\removefirstdot}" }

@preamble{ "\def\removefirstdot#1{\if.#1{}\else#1\fi}" }

@preamble{ "\providecommand{\multiletter}[1]{#1}\renewcommand{\multiletter}[1]{#1}" }

@preamble{ "\DeclareRobustCommand{\dutchPrefix}[2]{#2}" }

@preamble{ "\providecommand{\dutchPrefix}[2]{#2}\renewcommand{\dutchPrefix}[2]{#2}" }

@preamble{ "\newcommand{\skp}[3]{#2}" }

@preamble{"\newcommand{\focs       }[1]{Proceedings of the #1 {IEEE} Symposium on Foundations of Computer Science ({FOCS})}"}

@preamble{"\newcommand{\stoc       }[1]{Proceedings of the #1 {ACM} Symposium on the Theory of Computing ({STOC})}"}

@preamble{"\newcommand{\soda       }[1]{Proceedings of the #1 {ACM-SIAM} Symposium on Discrete Algorithms ({SODA})}"}

@preamble{"\newcommand{\stacs      }[1]{\if\lName1\skp{  }{Proceedings of the #1 Symposium on Theoretical Aspects of Computer Science ({STACS})}{                          }\else{STACS}\fi}"}

@preamble{"\newcommand{\itcs       }[1]{\if\lName1\skp{  }{Proceedings of the #1 Innovations in Theoretical Computer Science Conference ({ITCS})}{                         }\else{ITCS}\fi}"}

@preamble{"\newcommand{\fsttcs     }[1]{\if\lName1\skp{  }{Proceedings of the #1 International Conference on Foundations of Software Technology and Theoretical Computer Science ({FSTTCS})}{ }\else{FSTTCS}\fi}"}

@preamble{"\newcommand{\mfcs       }[1]{\if\lName1\skp{  }{Proceedings of the #1 International Symposium on Mathematical Foundations of Computer Science ({MFCS})}{        }\else{MFCS}\fi}"}

@preamble{"\newcommand{\ccc        }[1]{\if\lName1\skp{  }{Proceedings of the #1 {IEEE} Conference on Computational Complexity ({CCC})}{                                   }\else{CCC}\fi}"}

@preamble{"\newcommand{\isit       }[1]{\if\lName1\skp{  }{Proceedings of the #1 {IEEE} International Symposium on Information Theory ({ISIT})}{                           }\else{ISIT}\fi}"}

@preamble{"\newcommand{\colt       }[1]{\if\lName1\skp{  }{Proceedings of the #1 Conference On Learning Theory ({COLT})}{                                                  }\else{COLT}\fi}"}

@preamble{"\newcommand{\nips       }[1]{\if\lName1\skp{  }{Advances in Neural Information Processing Systems #1 ({NeurIPS})}{                                                 }\else{NeurIPS}\fi}"}

@preamble{"\newcommand{\aistats    }[1]{\if\lName1\skp{  }{Proceedings of the #1 International Conference on Artificial Intelligence and Statistics ({AISTATS})}{          }\else{AISTATS}\fi}"}

@preamble{"\newcommand{\icml       }[1]{\if\lName1\skp{  }{Proceedings of the #1 International Conference on Machine Learning ({ICML})}{                                   }\else{ICML}\fi}"}

@preamble{"\newcommand{\icalp      }[1]{\if\lName1\skp{  }{Proceedings of the #1 International Colloquium on Automata, Languages, and Programming ({ICALP})}{              }\else{ICALP}\fi}"}

@preamble{"\newcommand{\esa        }[1]{\if\lName1\skp{  }{Proceedings of the #1 Annual European Symposium on Algorithms ({ESA})}{                                         }\else{ESA}\fi}"}

@preamble{"\newcommand{\tqc        }[1]{\if\lName1\skp{  }{Proceedings of the #1 Conference on the Theory of Quantum Computation, Communication, and Cryptography ({TQC})}{}\else{TQC}\fi}"}

@preamble{"\newcommand{\isca        }[1]{\if\lName1\skp{  }{Proceedings of the #1 International Symposium on       Computer Architecture ({ISCA})}{}\else{ISCA}\fi}"}

@preamble{"\newcommand{\isaac      }[1]{\if\lName1\skp{  }{Proceedings of the #1 International Symposium on Algorithms and Computation ({ISAAC})}{                         }\else{ISAAC}\fi}"}

@preamble{"\newcommand{\aaai       }[1]{\if\lName1\skp{  }{Proceedings of the #1 AAAI Conference on Artificial Intelligence}{                                              }\else{AAAI}\fi}"}

@preamble{"\newcommand{\socg       }[1]{\if\lName1\skp{  }{Proceedings of the #1 Annual Symposium on Computational geometry}{                                              }\else{SoCG}\fi}"}

@preamble{"\newcommand{\sofsem     }[1]{\if\lName1\skp{  }{SOFSEM #1: Theory and Practice of Computer Science}{                                                            }\else{SOFSEM}\fi}"}

@preamble{"\newcommand{\ecc        }[1]{\if\lName1\skp{  }{#1 European Control Conference (ECC)}{                                                                          }\else{ECC}\fi}"}

@preamble{"\newcommand{\crypto     }[1]{\if\lName1\skp{  }{Advances in Cryptology -- CRYPTO #1}{                                                                           }\else{CRYPTO}\fi}"}

@preamble{"\newcommand{\asiacrypt  }[1]{\if\lName1\skp{  }{Advances in Cryptology -- ASIACRYPT #1}{                                                                        }\else{ASIACRYPT}\fi}"}

@preamble{"\newcommand{\eurocrypt  }[1]{\if\lName1\skp{  }{Advances in Cryptology -- EUROCRYPT #1}{                                                                        }\else{EUROCRYPT}\fi}"}

@preamble{"\newcommand{\pqcrypto   }[1]{\if\lName1\skp{  }{Post-Quantum Cryptography}{                                                                                     }\else{PQCrypto}\fi}"}

@preamble{"\newcommand{\scConference}[1]{\if\lName1\skp{  }{Proceedings of the International Conference for High Performance Computing, Networking, Storage and Analysis}{  }\else{SC}\fi}"}

@preamble{"\newcommand{\fccm}[1]{\if\lName1\skp{  }{#1 {IEEE} Annual International Symposium on Field-Programmable Custom Computing Machines}{  }\else{FCCM}\fi}"}

@preamble{"\newcommand{\lattice       }[1]{\if\lName1\skp{  }{Proceedings of the #1 International Symposium on Lattice Field Theory}{                                              }\else{Lattice}\fi}"}

@preamble{"\newcommand{\aft       }[1]{\if\lName1\skp{  }{Proceedings of the #1 ACM Conference on Advances in Financial Technologies}{                                              }\else{AFT}\fi}"}

@preamble{"\newcommand{\secConference       }[1]{\if\lName1\skp{  }{Proceedings of the IEEE/ACM #1 Symposium on Edge Computing}{                                              }\else{SEC}\fi}"}

@preamble{"\newcommand{\ims       }[1]{\if\lName1\skp{  }{#1 {IEEE} {MTT}-{S} International Microwave Symposium (IMS)}{                                              }\else{IMS}\fi}"}

@preamble{"\newcommand{\jacm          }{\if\lName1\skp{  }{Journal of the ACM}{                             }\else{Journal of the ACM}\fi}"}

@preamble{"\newcommand{\acmta         }{\if\lName1\skp{  }{ACM Transactions on Algorithms}{                 }\else{{ACM} Trans. Algorithms}\fi}"}

@preamble{"\newcommand{\acmtct        }{\if\lName1\skp{  }{ACM Transactions on Computation Theory}{         }\else{ACM Trans. Comput. Theory}\fi}"}

@preamble{"\newcommand{\acmtqc        }{\if\lName1\skp{  }{ACM Transactions on Quantum Computing}{          }\else{ACM Trans. Quantum Comput.}\fi}"}

@preamble{"\newcommand{\acmjetcs        }{\if\lName1\skp{  }{   ACM Journal on Emerging Technologies in Computing Systems }{          }\else{ACM J. Emerg. Technol. Comput. Syst.}\fi}"}

@preamble{"\newcommand{\canadianjmath }{\if\lName1\skp{  }{Canadian Journal of Mathematics      }{          }\else{Can. J. Math.}\fi}"}

@preamble{"\newcommand{\jams          }{\if\lName1\skp{  }{Journal of the AMS}{                             }\else{J. AMS}\fi}"}

@preamble{"\newcommand{\bullAMS        }{\if\lName1\skp{  }{Bulletin of the American Mathematical Society}{                                }\else{Bull. AMS}\fi}"}

@preamble{"\newcommand{\pams          }{\if\lName1\skp{  }{Proceedings of the AMS}{                         }\else{Proc. AMS}\fi}"}

@preamble{"\newcommand{\linalgappl    }{\if\lName1\skp{  }{Linear Algebra and its Applications}{            }\else{Linear Algebra App.}\fi}"}

@preamble{"\newcommand{\jalgo         }{\if\lName1\skp{  }{Journal of Algorithms}{                          }\else{J. Algorithms}\fi}"}

@preamble{"\newcommand{\jcss          }{\if\lName1\skp{  }{Journal of Computer and System Sciences}{        }\else{J. Comput. Syst. Sci.}\fi}"}

@preamble{"\newcommand{\jcomputapplmath}{\if\lName1\skp{  }{Journal of Computational and Applied Mathematics}{        }\else{J. Comput. Appl. Math.}\fi}"}

@preamble{"\newcommand{\cc            }{\if\lName1\skp{  }{Computational Complexity}{                       }\else{Comput. Complex.}\fi}"}

@preamble{"\newcommand{\algor         }{\if\lName1\skp{  }{Algorithmica}{                                   }\else{Algorithmica}\fi}"}

@preamble{"\newcommand{\comb          }{\if\lName1\skp{  }{Combinatorica}{                                  }\else{Combinatorica}\fi}"}

@preamble{"\newcommand{\cacm          }{\if\lName1\skp{  }{Communications of the ACM}{                      }\else{Commun. ACM}\fi}"}

@preamble{"\newcommand{\sigart        }{\if\lName1\skp{  }{SIGART Bulletin}{                                }\else{SIGART Bull.}\fi}"}

@preamble{"\newcommand{\sigactn       }{\if\lName1\skp{  }{SIGACT News}{                                    }\else{SIGACT News}\fi}"}

@preamble{"\newcommand{\eatcsbul      }{\if\lName1\skp{  }{Bulletin of the {EATCS}}{                        }\else{Bull. {EATCS}}\fi}"}

@preamble{"\newcommand{\siamrev       }{\if\lName1\skp{  }{SIAM Review}{                                    }\else{SIAM Rev.}\fi}"}

@preamble{"\newcommand{\siamjc        }{\if\lName1\skp{  }{SIAM Journal on Computing}{                      }\else{SIAM J. Comp.}\fi}"}

@preamble{"\newcommand{\siamjo        }{\if\lName1\skp{  }{SIAM Journal on Optimization}{                   }\else{SIAM J. Opt.}\fi}"}

@preamble{"\newcommand{\siamjdm       }{\if\lName1\skp{  }{SIAM Journal on Discrete Mathematics}{           }\else{SIAM J. Disc. Math.}\fi}"}

@preamble{"\newcommand{\siamjnum      }{\if\lName1\skp{  }{SIAM Journal on Numerical Analysis}{             }\else{SIAM J. Num. Anal.}\fi}"}

@preamble{"\newcommand{\siamjmathanal }{\if\lName1\skp{  }{SIAM Journal on Mathematical Analysis}{          }\else{SIAM J. Math. Anal.}\fi}"}

@preamble{"\newcommand{\discmath      }{\if\lName1\skp{  }{Discrete Mathematics}{                           }\else{Disc. Math.}\fi}"}

@preamble{"\newcommand{\das           }{\if\lName1\skp{  }{Discrete Applied Mathematics}{                   }\else{Disc. App. Math.}\fi}"}

@preamble{"\newcommand{\annmath      }{\if\lName1\skp{  }{Annals of Mathematics}{              }\else{Ann. Math.}\fi}"}

@preamble{"\newcommand{\amatstat      }{\if\lName1\skp{  }{Annals of Mathematical Statistics}{              }\else{Ann. Math. Stat.}\fi}"}

@preamble{"\newcommand{\rms           }{\if\lName1\skp{  }{Russian Mathematical Surveys}{                   }\else{Russ. Math. Surv.}\fi}"}

@preamble{"\newcommand{\invmath       }{\if\lName1\skp{  }{Inventiones Mathematicae}{                       }\else{Inv. Math.}\fi}"}

@preamble{"\newcommand{\jnumber       }{\if\lName1\skp{  }{Journal of Number Theory}{                       }\else{J. Num. Th.}\fi}"}

@preamble{"\newcommand{\tcs           }{\if\lName1\skp{  }{Theoretical Computer Science}{                   }\else{Theor. Comput. Sci.}\fi}"}

@preamble{"\newcommand{\numeralgorithms}{\if\lName1\skp{  }{Numerical Algorithms}{                          }\else{Numer. Algorithms}\fi}"}

@preamble{"\newcommand{\toc           }{\if\lName1\skp{  }{Theory of Computing}{                            }\else{Theory Comput.}\fi}"}

@preamble{"\newcommand{\cjtcs         }{\if\lName1\skp{  }{Chicago Journal of Theoretical Computer Science}{}\else{Chicago J. Theoret. Comput. Sci.}\fi}"}

@preamble{"\newcommand{\mathprogram   }{\if\lName1\skp{  }{Mathematical Programming}{}\else{Math. Program.}\fi}"}

@preamble{"\newcommand{\mathcomput    }{\if\lName1\skp{  }{Mathematics of Computation}{}\else{Math. Comput.}\fi}"}

@preamble{"\newcommand{\jfourieranalappl   }{\if\lName1\skp{  }{Journal of Fourier Analysis and Applications}{}\else{J. Fourier Anal. Appl.}\fi}"}

@preamble{"\newcommand{\dcg           }{\if\lName1\skp{  }{Discrete \& Computational Geometry}{}\else{Discrete Comput. Geom.}\fi}"}

@preamble{"\newcommand{\randstructalg }{\if\lName1\skp{  }{Random Structures \& Algorithms}{}\else{Rand. Struct. Algorithms}\fi}"}

@preamble{"\newcommand{\intjunconvent }{\if\lName1\skp{  }{International Journal of Unconventional Computing}{}\else{Int. J. Unconv. Comput.}\fi}"}

@preamble{"\newcommand{\machlearnscitech }{\if\lName1\skp{  }{Machine Learning: Science and Technology}{}\else{Mach. Learn.: Sci. Technol.}\fi}"}

@preamble{"\newcommand{\machlearning  }{\if\lName1\skp{  }{Machine Learning}{}\else{Mach. Learn.}\fi}"}

@preamble{"\newcommand{\neuralprocesslett } {\if\lName1\skp{  }{Neural Processing Letters}{}\else{Neural Process. Lett.}\fi}"}

@preamble{"\newcommand{\neuralcomput }{\if\lName1\skp{  }{Neural Computation}{}\else{Neural Comput.}\fi}"}

@preamble{"\newcommand{\frontartifintell}{\if\lName1\skp{  }{Frontiers in Artificial Intelligence}{}\else{Front. Artif. Intell.}\fi}"}

@preamble{"\newcommand{\jgloboptim}{\if\lName1\skp{  }{Journal of Global Optimization}{}\else{J. Glob. Optim.}\fi}"}

@preamble{"\newcommand{\epjdatasci}{\if\lName1\skp{  }{EPJ Data Science}{}\else{EPJ Data Sci.}\fi}"}

@preamble{"\newcommand{\epjquantumtechnol}{\if\lName1\skp{  }{EPJ Quantum Technology}{}\else{EPJ Quantum Technol.}\fi}"}

@preamble{"\newcommand{\applsci       }{\if\lName1\skp{  }{Applied Sciences}{    }\else{Appl. Sci.}\fi}"}

@preamble{"\newcommand{\applphysrev   }{\if\lName1\skp{  }{Applied Physics Reviews}{    }\else{Appl. Phys. Rev.}\fi}"}

@preamble{"\newcommand{\advquantumtechnol          }{\if\lName1\skp{  }{Advanced Quantum Technologies}{    }\else{Adv. Quantum Technol.}\fi}"}

@preamble{"\newcommand{\annphys       }{\if\lName1\skp{  }{Annals of Physics}{    }\else{Ann. Phys.}\fi}"}

@preamble{"\newcommand{\annualrevCMP          }{\if\lName1\skp{  }{Annual Review of Condensed Matter Physics}{    }\else{Annu. Rev. Condens. Matter Phys.}\fi}"}

@preamble{"\newcommand{\annualrevNPS          }{\if\lName1\skp{  }{Annual Review of Nuclear and Particle Science}{    }\else{Annu. Rev. Nucl. Part. Sci.}\fi}"}

@preamble{"\newcommand{\quantum       }{\if\lName1\skp{  }{Quantum}{                                          }\else{Quantum}\fi}"}

@preamble{"\newcommand{\quantumscitechnol       }{\if\lName1\skp{  }{Quantum Science and Technology}{                                          }\else{Quantum Sci. Technol.}\fi}"}

@preamble{"\newcommand{\cmp           }{\if\lName1\skp{  }{Communications in Mathematical Physics}{             }\else{Commun. Math. Phys.}\fi}"}

@preamble{"\newcommand{\frontphys     }{\if\lName1\skp{  }{Frontiers in Physics}{                               }\else{Front. Phys.}\fi}"}

@preamble{"\newcommand{\jmp           }{\if\lName1\skp{  }{Journal of Mathematical Physics}{                    }\else{J. Math. Phys.}\fi}"}

@preamble{"\newcommand{\rspa          }{\if\lName1\skp{  }{Proceedings of the Royal Society A}{                 }\else{Proc. R. Soc. A}\fi}"}

@preamble{"\newcommand{\philostransroyal}{\if\lName1\skp{  }{Philosophical Transactions of the Royal Society A}{                 }\else{Philos. Trans. R. Soc. A}\fi}"}

@preamble{"\newcommand{\qic           }{\if\lName1\skp{  }{Quantum Information and Computation}{                }\else{Quantum Inf. Comput.}\fi}"}

@preamble{"\newcommand{\qip           }{\if\lName1\skp{  }{Quantum Information Processing}{                }\else{Quantum Inf. Process.}\fi}"}

@preamble{"\newcommand{\physrev       }{\if\lName1\skp{  }{Physical Review}{                                    }\else{Phys. Rev.}\fi}"}

@preamble{"\newcommand{\pra           }{\if\lName1\skp{  }{Physical Review A}{                                  }\else{Phys. Rev. A}\fi}"}

@preamble{"\newcommand{\prb           }{\if\lName1\skp{  }{Physical Review B}{                                  }\else{Phys. Rev. B}\fi}"}

@preamble{"\newcommand{\prc           }{\if\lName1\skp{  }{Physical Review C}{                                  }\else{Phys. Rev. C}\fi}"}

@preamble{"\newcommand{\prd           }{\if\lName1\skp{  }{Physical Review D}{                                  }\else{Phys. Rev. D}\fi}"}

@preamble{"\newcommand{\pre           }{\if\lName1\skp{  }{Physical Review E}{                                  }\else{Phys. Rev. E}\fi}"}

@preamble{"\newcommand{\prr           }{\if\lName1\skp{  }{Physical Review Research}{                           }\else{Phys. Rev. Res.}\fi}"}

@preamble{"\newcommand{\prx           }{\if\lName1\skp{  }{Physical Review X}{                                  }\else{Phys. Rev. X}\fi}"}

@preamble{"\newcommand{\prxq          }{\if\lName1\skp{  }{PRX Quantum}{                                        }\else{PRX Quantum}\fi}"}

@preamble{"\newcommand{\prl           }{\if\lName1\skp{  }{Phys. Rev. Lett.}{                            }\else{Phys. Rev. Lett.}\fi}"}

@preamble{"\newcommand{\europhyslett  }{\if\lName1\skp{  }{Europhysics Letters}{                                }\else{Europhys. Lett.}\fi}"}

@preamble{"\newcommand{\epja          }{\if\lName1\skp{  }{The European Physical Journal A}{                    }\else{Euro. Phys. J. A}\fi}"}

@preamble{"\newcommand{\epjd          }{\if\lName1\skp{  }{The European Physical Journal D}{                    }\else{Euro. Phys. J. D}\fi}"}

@preamble{"\newcommand{\njp           }{\if\lName1\skp{  }{New Journal of Physics}{                             }\else{New J. Phys.}\fi}"}

@preamble{"\newcommand{\prapp         }{\if\lName1\skp{  }{Physical Review Applied}{                            }\else{Phys. Rev. Appl.}\fi}"}

@preamble{"\newcommand{\physrep       }{\if\lName1\skp{  }{Physics Reports}{                                    }\else{Phys. Rep.}\fi}"}

@preamble{"\newcommand{\rmp           }{\if\lName1\skp{  }{Reviews of Modern Physics}{                          }\else{Rev. Mod. Phys.}\fi}"}

@preamble{"\newcommand{\repprogphys   }{\if\lName1\skp{  }{Reports on Progress in Physics}{                     }\else{Rep. Prog. Phys.}\fi}"}

@preamble{"\newcommand{\physplasmas   }{\if\lName1\skp{  }{Physics of Plasmas}{                                 }\else{Phys. Plasmas}\fi}"}

@preamble{"\newcommand{\phystoday     }{\if\lName1\skp{  }{Physics Today}{                                      }\else{Phys. Today}\fi}"}

@preamble{"\newcommand{\physics       }{\if\lName1\skp{  }{Physics}{                                            }\else{Phys.}\fi}"}

@preamble{"\newcommand{\nature        }{\if\lName1\skp{  }{Nature}{                                             }\else{Nature}\fi}"}

@preamble{"\newcommand{\natcomm       }{\if\lName1\skp{  }{Nature Communications}{                              }\else{Nat. Commun.}\fi}"}

@preamble{"\newcommand{\natcomputsci  }{\if\lName1\skp{  }{Nature Computational Science}{                       }\else{Nat. Comput. Sci.}\fi}"}

@preamble{"\newcommand{\natphys       }{\if\lName1\skp{  }{Nature Physics}{                                     }\else{Nat. Phys.}\fi}"}

@preamble{"\newcommand{\natphotonics  }{\if\lName1\skp{  }{Nature Photonics}{                                     }\else{Nat. Photonics}\fi}"}

@preamble{"\newcommand{\natrevphys    }{\if\lName1\skp{  }{Nature Reviews Physics}{                                     }\else{Nat. Rev. Phys.}\fi}"}

@preamble{"\newcommand{\natrevmater   }{\if\lName1\skp{  }{Nature Reviews Materials}{                                     }\else{Nat. Rev. Mater.}\fi}"}

@preamble{"\newcommand{\natrevmethodsprimers}{\if\lName1\skp{}{Nature Reviews Methods Primers}{                               }\else{Nat. Rev. Methods Primers}\fi}"}

@preamble{"\newcommand{\npjqi         }{\if\lName1\skp{  }{npj Quantum Information}{                            }\else{npj Quant. Inf.}\fi}"}

@preamble{"\newcommand{\scirep        }{\if\lName1\skp{  }{Scientific Reports}{                                 }\else{Sci. Rep.}\fi}"}

@preamble{"\newcommand{\science       }{\if\lName1\skp{  }{Science}{                                            }\else{Science}\fi}"}

@preamble{"\newcommand{\sciadv      }{\if\lName1\skp{  }{Science Advances}{                                   }\else{Sci. Adv.}\fi}"}

@preamble{"\newcommand{\scibull      }{\if\lName1\skp{  }{Science Bulletin}{                                   }\else{Sci. Bull.}\fi}"}

@preamble{"\newcommand{\jchemphys           }{\if\lName1\skp{  }{The Journal of Chemical Physics}{ }\else{J. Chem. Phys.}\fi}"}

@preamble{"\newcommand{\jphyschemlett      }{\if\lName1\skp{  }{The Journal of Physical Chemistry Letters}{ }\else{J. Phys. Chem. Lett.}\fi}"}

@preamble{"\newcommand{\jpa           }{\if\lName1\skp{  }{Journal of Physics A: Mathematical and Theoretical}{ }\else{J. Phys. A}\fi}"}

@preamble{"\newcommand{\jpg           }{\if\lName1\skp{  }{Journal of Physics G: Nuclear and Particle Physics}{ }\else{J. Phys. G}\fi}"}

@preamble{"\newcommand{\ijtp          }{\if\lName1\skp{  }{International Journal of Theoretical Physics}{       }\else{Int. J. Th. Phys.}\fi}"}

@preamble{"\newcommand{\jmo           }{\if\lName1\skp{  }{Journal of Modern Optics}{                           }\else{J. Mod. Opt.}\fi}"}

@preamble{"\newcommand{\jhep           }{\if\lName1\skp{  }{Journal of High Energy Physics}{                           }\else{J. High Energy Phys.}\fi}"}

@preamble{"\newcommand{\jstatph       }{\if\lName1\skp{  }{Journal of Statistical Physics}{                     }\else{J. Stat. Phys.}\fi}"}

@preamble{"\newcommand{\jcompphys       }{\if\lName1\skp{  }{Journal of Computational Physics}{                 }\else{J. Comput. Phys.}\fi}"}

@preamble{"\newcommand{\computphyscommun}{\if\lName1\skp{  }{Computer Physics Communications}{               }\else{Comput. Phys. Commun.}\fi}"}

@preamble{"\newcommand{\jstatmech     }{\if\lName1\skp{  }{Journal of Statistical Mechanics: Theory and Experiment}{ }\else{J. Stat. Mech. Theory Exp.}\fi}"}

@preamble{"\newcommand{\pnas          }{\if\lName1\skp{  }{Proceedings of the National Academy of Sciences}{    }\else{Proc. Natl. Acad. Sci.}\fi}"}

@preamble{"\newcommand{\avsquantsci          }{\if\lName1\skp{  }{AVS Quantum Science}{    }\else{AVS Quantum Sci.}\fi}"}

@preamble{"\newcommand{\quantummachintell    }{\if\lName1\skp{  }{Quantum Machine Intelligence}{    }\else{Quantum Mach. Intell.}\fi}"}

@preamble{"\newcommand{\natmachintell    }{\if\lName1\skp{  }{Nature Machine Intelligence}{    }\else{Nat. Mach. Intell.}\fi}"}

@preamble{"\newcommand{\scichinainfsci   }{\if\lName1\skp{  }{ Science China Information Sciences}{    }\else{Sci. China Inf. Sci.}\fi}"}

@preamble{"\newcommand{\jmagnreson   }{\if\lName1\skp{  }{Journal of Magnetic Resonance}{    }\else{J. Magn. Reson.}\fi}"}

@preamble{"\newcommand{\lncs          }{\if\lName1\skp{  }{Lecture Notes in Computer Science}{                  }\else{L. Notes Comp. Sci.}\fi}"}

@preamble{"\newcommand{\lnai          }{\if\lName1\skp{  }{Lecture Notes in Artificial Intelligence}{           }\else{L. Notes Art. Int.}\fi}"}

@preamble{"\newcommand{\lnm           }{\if\lName1\skp{  }{Lecture Notes in Mathematics}{                       }\else{L. Notes Math.}\fi}"}

@preamble{"\newcommand{\tams          }{\if\lName1\skp{  }{Transactions of the American Mathematical Society}{  }\else{Trans. AMS}\fi}"}

@preamble{"\newcommand{\ieeetit       }{\if\lName1\skp{  }{{IEEE} Transactions on Information Theory}{          }\else{{IEEE} Trans. Inf. Theory}\fi}"}

@preamble{"\newcommand{\ieeetnnls       }{\if\lName1\skp{  }{{IEEE} Transactions on Neural Networks and Learning Systems}{          }\else{{IEEE} Trans. Neural Netw. Learn. Syst.}\fi}"}

@preamble{"\newcommand{\ieeetcad       }{\if\lName1\skp{  }{{IEEE} Transactions on Computer-Aided Design of Integrated Circuits and Systems}{          }\else{{IEEE} Trans. Comput.-Aided Des. Integr. Circuits Syst.}\fi}"}

@preamble{"\newcommand{\ieeetqe       }{\if\lName1\skp{  }{{IEEE} Transactions on Quantum Engineering}{          }\else{{IEEE} Trans. Quantum Eng.}\fi}"}

@preamble{"\newcommand{\ieeejsac       }{\if\lName1\skp{  }{{IEEE} Journal on Selected Areas in Communications}{          }\else{{IEEE} J. Sel. Areas Commun.}\fi}"}

@preamble{"\newcommand{\ieeebits       }{\if\lName1\skp{  }{{IEEE} {BITS} the Information Theory Magazine}{          }\else{{IEEE} {BITS} Inf. Theory Mag.}\fi}"}

@preamble{"\newcommand{\quantumeng       }{\if\lName1\skp{  }{Quantum Engineering}{          }\else{Quantum Eng.}\fi}"}

@preamble{"\newcommand{\iscs          }{\if\lName1\skp{  }{International Series in Computer Science}{           }\else{Int. Ser. Comp. Sci.}\fi}"}

@preamble{"\newcommand{\tocl          }{\if\lName1\skp{  }{Theory of Computing Library}{                        }\else{Th. Comp. Lib.}\fi}"}

@preamble{"\newcommand{\actanumer     }{\if\lName1\skp{  }{Acta Numerica}{                        }\else{Acta Numer.}\fi}"}

@preamble{"\newcommand{\jderiv     }{\if\lName1\skp{  }{The Journal of Derivatives}{                        }\else{J. Deriv.}\fi}"}

@preamble{"\newcommand{\chemrev     }{\if\lName1\skp{  }{Chemical Reviews}{                        }\else{Chem. Rev.}\fi}"}

@preamble{"\newcommand{\WIREsCMS     }{\if\lName1\skp{  }{WIREs Molecular Computational Science}{                        }\else{WIREs Comput. Mol. Sci.}\fi}"}

@preamble{"\newcommand{\accchemres     }{\if\lName1\skp{  }{Accounts of Chemical Research}{                        }\else{Acc. Chem. Res.}\fi}"}

@preamble{"\newcommand{\chemphyslett     }{\if\lName1\skp{  }{Chemical Physics Letters}{                        }\else{Chem. Phys. Lett.}\fi}"}

@preamble{"\newcommand{\molphys     }{\if\lName1\skp{  }{Molecular Physics}{                        }\else{Mol. Phys.}\fi}"}

@preamble{"\newcommand{\commchem     }{\if\lName1\skp{  }{Communications Chemistry}{                        }\else{Commun. Chem.}\fi}"}

@preamble{"\newcommand{\acscentsci     }{\if\lName1\skp{  }{ACS Central Science}{                        }\else{ACS Cent. Sci.}\fi}"}

@preamble{"\newcommand{\jchemtheorycomput}{\if\lName1\skp{  }{Journal of Chemical Theory and Computation}{                        }\else{J. Chem. Theory Comput.}\fi}"}

@preamble{"\newcommand{\chemsci        }{\if\lName1\skp{  }{Chemical Science}{                        }\else{Chem. Sci.}\fi}"}

@preamble{"\newcommand{\intjqchem        }{\if\lName1\skp{  }{International journal of quantum chemistry}{                        }\else{Int. J. Quantum Chem.}\fi}"}

@preamble{"\newcommand{\jfqa        }{\if\lName1\skp{  }{Journal of Financial and Quantitative Analysis}{                        }\else{J. Financial Quant. Anal.}\fi}"}

@unpublished{chakraborty2025quantum,
  title={Quantum singular value transformation without block encodings: Near-optimal complexity with minimal ancilla},
  author={Chakraborty, Shantanav and Hazra, Soumyabrata and Li, Tongyang and Shao, Changpeng and Wang, Xinzhao and Zhang, Yuxin},
  note={\arxiv{2504.02385}},
  year={2025}
}

@Article{	  childs2021TheoryTrotter,
  author	= {Andrew M. Childs and Yuan Su and Minh C. Tran and Nathan
		  Wiebe and Shuchen Zhu},
  doi		= {10.1103/physrevx.11.011020},
  journal	= {\prx},
  month		= {2},
  note		= {\arxiv{1912.08854}},
  number	= {1},
  publisher	= {American Physical Society ({APS})},
  title		= {Theory of Trotter Error with Commutator Scaling},
  volume	= {11},
  year		= 2021
}

@InProceedings{	  gilyen2018QSingValTransf,
  author	= {Andr{\'a}s Gily{\'e}n and Yuan Su and Guang Hao Low and
		  Nathan Wiebe},
  booktitle	= {\stoc{51st}},
  doi		= {10.1145/3313276.3316366},
  note		= {\arxiv{1806.01838}},
  numpages	= {12},
  pages		= {193--204},
  title		= {Quantum singular value transformation and beyond:
		  {E}xponential improvements for quantum matrix arithmetics},
  year		= {2019}
}

@Unpublished{	  low2019Multiproduct,
  author	= {Low, Guang Hao and Kliuchnikov, Vadym and Wiebe, Nathan},
  journal	= {arXiv preprint arXiv:1907.11679},
  note		= {\arxiv{1907.11679}},
  title		= {Well-conditioned multiproduct Hamiltonian simulation},
  year		= {2019}
}

@unpublished{mazumder2026resource,
  title={Resource-efficient quantum eigenvalue transform with commutator scaling},
  author={Mazumder, Arul Rhik and Watson, James D and Wang, Samson},
  year={2026},
  note={\arxiv{2608.13862}}
}

@article{mizuta2026commutator,
  title={On the commutator scaling in Hamiltonian simulation with multi-product formulas},
  author={Mizuta, Kaoru},
  journal={Quantum},
  volume={10},
  pages={1974},
  year={2026},
  publisher={Verein zur F{\"o}rderung des Open Access Publizierens in den Quantenwissenschaften},
note={\arxiv{2507.06557}},
doi={10.22331/q-2026-01-19-1974}
}

@article{watson2024exponentiallyReducedTrotter,
  title = {Exponentially Reduced Circuit Depths Using Trotter Error Mitigation},
  author = {Watson, James D. and Watkins, Jacob},
  journal = {PRX Quantum},
  volume = {6},
  issue = {3},
  pages = {030325},
  numpages = {31},
  year = {2025},
  month = {Aug},
  publisher = {American Physical Society},
  doi = {10.1103/kw39-yxq5},
  note={\arxiv{2408.14385}}
}

\end{document}